\documentclass[11pt,letterpaper]{article}
\usepackage[margin=1in]{geometry}

\usepackage{amsmath, amsthm, amsfonts, amssymb}
\usepackage{dsfont}
\usepackage{autobreak}
\allowdisplaybreaks[4]
\usepackage{booktabs}
\usepackage{url}
\usepackage{appendix}
\usepackage{subfigure}
\usepackage{graphicx}
\usepackage{enumitem}
\usepackage[ruled, linesnumbered]{algorithm2e}

\usepackage{xcolor}
\usepackage[
    hypertexnames=false,
    colorlinks=true,
    linkcolor=blue,
    citecolor=blue,
    urlcolor=blue
]{hyperref}

\usepackage{tikz}
\usetikzlibrary{arrows.meta,calc}
\definecolor{ink}{RGB}{23,57,83}
\definecolor{sea}{RGB}{0,111,119}
\definecolor{rust}{RGB}{179,68,27}
\definecolor{slate}{RGB}{81,98,110}

\newtheorem{theorem}{Theorem}[section]

\newtheorem{lemma}[theorem]{Lemma}

\newtheorem{claim}[theorem]{Claim}

\newenvironment{proofof}[1]{\begin{proof}[Proof of #1]}{\end{proof}}

\newcommand{\opt}{\mathrm{OPT}}
\newcommand{\F}{\mathcal F}

\newcommand{\eps}{\epsilon}

\tikzset{paper/.style={font=\small,draw=ink,text=ink,line cap=round,line join=round,>={Stealth[length=4pt,width=4pt]}},
client/.style={circle,fill=ink,draw=white,line width=.35pt,inner sep=0pt,minimum size=5pt},
site/.style={rectangle,draw=ink,line width=.85pt,fill=white,minimum size=6.5pt,inner sep=0pt},
guide/.style={dashed,draw=slate,thin},axis/.style={draw=slate,thin,->}}
\setlist{leftmargin=1.8em,itemsep=2pt,topsep=4pt,parsep=0pt}
\title{A Combinatorial $(9+\epsilon)$-Approximation for $k$-Means with Outliers}
\author{Tianle Jiang\thanks{Supported by NSF grant IIS-2402823.}\\
Duke University\\
\texttt{tianle.jiang@duke.edu}
}
\date{}

\begin{document}
\maketitle

\begin{abstract}
In the $k$-Means with Outliers problem, we are given a set of points and a set of candidate centers in a metric space. The goal is to open $k$ centers and discard $z$ points so as to minimize the sum of squared distances from the remaining points to their nearest open centers. We give a deterministic combinatorial $(9+\epsilon)$-approximation algorithm that runs in $2^{O(1/\epsilon^3)}N^4\log N$ time, where $N$ is the total number of points and candidate centers. This significantly improves upon the previous $(53.002+\epsilon)$-approximation based on iterative rounding with $N^{O(1/\epsilon^3)}$ runtime, and even matches the best known approximation ratio of combinatorial algorithms for standard $k$-Means.
\end{abstract}

\section{Introduction}

$k$-Means is one of the most extensively studied clustering problems. In the standard $k$-Means problem, we are given a set of points and a set of candidate centers. The goal is to open $k$ centers so as to minimize the sum of squared distances from the points to their nearest open centers. A well-known issue with this objective is its sensitivity to outliers. For example, a single point sufficiently far away from all the other points can force an optimal solution to open a center exclusively for this point, leaving only $k-1$ centers for the remaining points.

Motivated by this concern, Charikar et al.~\cite{soda/CharikarKMN01} introduced the class of \emph{Clustering with Outliers} problems, also known as \emph{Robust Clustering}. Given an \emph{outlier budget} $z$, we are allowed to discard $z$ points as outliers before evaluating the clustering objective. This formulation offers a unified perspective on outlier detection and clustering, as the outliers are precisely the points whose removal leads to the smallest clustering cost.

In this paper, we study \emph{$k$-Means with Outliers}. Krishnaswamy et al.~\cite{stoc/KrishnaswamyLS18} gave the first constant-factor approximation for this problem, achieving a ratio of $53.002+\eps$ for any constant $\eps>0$. Their algorithm enumerates a collection of subinstances and applies iterative rounding to a strengthened linear programming (LP) relaxation in each subinstance. The resulting high-degree polynomial running time makes it difficult to apply to large datasets.

Since $k$-Means is a widely used primitive in machine learning and data mining, scalable algorithms for $k$-Means with Outliers have recently gained continuous attention. The goal is to design algorithms with runtime near-linear in the size of the input dataset. However, all scalable algorithms in this direction that achieve a constant factor approximation (such as~\cite{aistats/ImQMSZ20,icml/HuangFH0024,corr/JiangZ26}) require relaxations: they either allow opening more than $k$ centers, discarding more than $z$ points, or require additional assumptions on the sizes of the optimal clusters. For arbitrary instances, improving the approximation ratio of $53.002+\eps$ while strictly satisfying both $k$ centers and $z$ outliers remains open. It is also unclear whether a combinatorial algorithm without relying on solving LP can achieve any constant approximation ratio.

\subsection{Our Result}

We give a deterministic combinatorial approximation algorithm for $k$-Means with Outliers. We consider the same setting as Krishnaswamy et al.~\cite{stoc/KrishnaswamyLS18}, where the set $X$ of input points and the set $\F$ of candidate centers lie in a common general metric space and may not coincide. We write $N=|X|+|\F|$.

\begin{theorem}
\label{thm:main}
    For every $0<\eps<1$, there is a deterministic combinatorial $(9+\eps)$-approximation algorithm for $k$-Means with Outliers that runs in $2^{O(1/\eps^3)}N^4\log N$ time.
\end{theorem}

In addition to improving the approximation ratio from $53.002+\eps$ to $9+\eps$, our algorithm does not require solving any LP. While the running time of Krishnaswamy et al.~\cite{stoc/KrishnaswamyLS18} is $N^{O(1/\eps^3)}$, the exponent of $N$ in our running time is independent of $\eps$.

Moreover, our approximation ratio matches the best known ratio achieved by a combinatorial algorithm even for standard $k$-Means in general metric spaces~\cite{siamcomp/AhmadianNSW20}. The exponent in the running time of their algorithm depends on $\eps$. To the best of our knowledge, all algorithms achieving an approximation ratio below $9$ in this general setting use linear programming, including the dual fitting algorithms of~\cite{focs/CharikarCGGLW25,corr/AnandCCGGLSW26}, which solve auxiliary LPs to decide whether a center can be opened.

\subsection{Related Work}

\paragraph{Standard $k$-Median and $k$-Means.}
In standard $k$-Median, the objective is to minimize the sum of distances to the nearest open centers. There is a long line of work on approximation algorithms for standard $k$-Median~\cite{jcss/CharikarGTS02,focs/CharikarG99,jacm/JainV01,jacm/JainMMSV03,siamcomp/AryaGKMMP04,icalp/CharikarL12,siamcomp/LiS16,talg/ByrkaPRST17,soda/Cohen-AddadGHOS22,soda/Cohen-Addad0LS23,soda/GowdaPST23,stoc/Cohen-Addad0LSS25,corr/ByrkaGHLWW26,corr/Buhai26a,corr/Buhai26b,corr/Byrka26} and standard $k$-Means~\cite{corr/GuptaT08,siamcomp/AhmadianNSW20,focs/CharikarCGGLW25,corr/ByrkaGHLWW26,corr/AnandCCGGLSW26}. For rational distances, recent preprints by OpenAI~\cite{OpenAI26} and Zhu~\cite{Zhu26} report approximation ratios of $1+2/e+\eps$ and $1+8/e+\eps$, respectively, matching the corresponding hardness of approximation up to $\eps$~\cite{stoc/JainMS02,siamcomp/AhmadianNSW20}.

In Euclidean spaces, both problems admit polynomial-time approximation schemes for fixed dimension~\cite{stoc/AroraRR98,siamcomp/KolliopoulosR07,siamcomp/Cohen-AddadKM19,siamcomp/FriggstadRS19,jacm/Cohen-AddadFS21,compgeom/Cohen-AddadSSS26a} or fixed $k$~\cite{jacm/KumarSS10}. When both $k$ and the dimension are part of the input~\cite{comgeo/KanungoMNPSW04,siamcomp/AhmadianNSW20,ipl/GrandoniORSV22,stoc/Cohen-AddadEMN22,stoc/CharikarCGGLW26,corr/AnandCCGGLSW26}, the best known approximation ratios are $1.71955$ for Euclidean $k$-Median and $11/3+\eps$ for Euclidean $k$-Means, both due to Byrka et al.~\cite{corr/Byrka26}, even with a given set of candidate centers. See also~\cite{soda/ArthurV07,icml/LattanziS19,icml/ChooGPR20,nips/HuangFH0023,soda/JiangJLL26} for work on fast algorithms for Euclidean $k$-Means.

\paragraph{Clustering with Outliers.}
Following the bicriteria approximation of Charikar et al.~\cite{soda/CharikarKMN01}, Chen~\cite{soda/Chen08} gave the first constant-factor approximation for $k$-Median with Outliers satisfying both cardinality constraints. Krishnaswamy et al.~\cite{stoc/KrishnaswamyLS18} gave a common framework for $k$-Median and $k$-Means with Outliers, achieving approximation ratios of $7.081+\eps$ and $53.002+\eps$, respectively. Gupta et al.~\cite{mp/GuptaMZ25} improved the former to $6.994+\eps$. Friggstad et al.~\cite{talg/FriggstadKRS19} obtained a bicriteria $(25+\eps)$-approximation for $k$-Means with Outliers that allows using $(1+\eps)k$ centers. There has also been extensive work on fixed-parameter approximation algorithms, where $k,z$, or both are viewed as parameters~\cite{icalp/Cohen-AddadG0LL19,isaac/FengZHXW19,cocoon/ChenHXXZ23,jair/AgrawalISX23,isaac/Jaiswal023,mfcs/0025HF24,aaai/ZhangPLHLF26}.

There are also other variants of clustering with outliers beyond classical $k$-Median and $k$-Means. Capacitated versions have been studied in~\cite{ipco/DabasGG24,corr/FriggstadW26,corr/Dabas26}. For the squared-distance version of Facility Location with Outliers, Ren and Tian~\cite{ort/RenT21} gave a $9$-approximation, and a recent preprint by Luo~\cite{corr/Luo26} reports a $2.16995$-approximation.

\paragraph{Scalable algorithms.} In the machine learning literature, a long line of work studies scalable algorithms for $k$-Means with Outliers~\cite{sdm/ChawlaG13, pvldb/GuptaKLMV17,nips/BhaskaraVX19,uai/DeshpandeKP20,icml/GrunauR22,icml/HuangFH0024,aistats/ImQMSZ20,corr/JiangZ26}. These algorithms are implementable with reasonable runtime and have been tested on large-scale real-world datasets. While many of these works prove constant-factor approximation, they usually rely on using more than $k$ centers or discarding more than $z$ outliers (while still comparing against the optimal solution that strictly obeys these constraints), or require additional assumptions on the input. The algorithm in this paper does not need any of these relaxations.

\subsection{Proof Overview}
\label{sec:overview}

Following a classical approach for approximating $k$-Median and $k$-Means~\cite{jacm/JainV01,soda/Chen08,siamcomp/AhmadianNSW20}, we consider the following relaxation of $k$-Means with Outliers, known as \emph{Facility Location with Outliers}. We still discard $z$ points, but may open any number of centers (facilities) at a cost of $p$ each, and each remaining point is assigned to the nearest center. As we increase $p$, the optimal number of centers can only decrease. If for some $p$ an optimal solution opens exactly $k$ centers, it is also optimal for our original problem, since every solution with $k$ centers incurs the same additional cost of $kp$. We vary $p$ in a simple primal-dual algorithm for Facility Location with Outliers~\cite{soda/CharikarKMN01}. In the main case, we find two solutions at arbitrarily close opening costs, one with at most $k$ centers and the other with more than $k$. Interpolating between them gives us a solution with $k$ centers, $z$ outliers and assignment cost at most $9\opt+18p$ (Lemma~\ref{lem:price}). Thus, if $18p\leq\eps\opt$, we already have a $(9+\eps)$-approximation.

It remains to consider the case where the opening cost $p$ is large, i.e. $p>\eps\opt/18$. Since centers are expensive, we expect each cluster to justify opening a center on its own, either by its size or by its distance from the other clusters. Consider an optimal cluster of $q$ points whose center is at distance $r$ from the nearest other optimal center. We show in Lemma~\ref{lem:few} that \emph{all but $O(1/\eps)$ optimal clusters} satisfy $qr^2=\Omega(p)$. Thus the smaller a cluster is, the more isolated it has to be.

\paragraph{Growing balls based on both radius and size.}
This suggests using local density-based methods to partition the points into \emph{cells}, so that the points belonging to each cell should preferably be assigned to the same center. Since we know neither the optimal centers nor the cluster sizes, we grow balls at the same rate around all candidate centers. Initially there are no cells. In each ball we count only points that do not yet belong to a cell. As soon as the product of this count and the squared radius reaches $M=\Theta(\epsilon^2p)$, these points form a cell. The ball continues to grow, and each point it reaches joins the cell \emph{unless} it already belongs to another cell, breaking ties in a fixed order over the centers. We stop when every point belongs to a cell.

\paragraph{Two key properties of the partition.}
The cell partition provides a strong suggestion on which points should belong to the same cluster. But there may be more than $k$ cells, and each cell can contain outliers. We need to identify the inliers from each cell and assign them to $k$ centers. In order to efficiently search for the inliers, we prove the existence of a good approximate solution that is not \emph{too scattered} across the cells. In Lemma~\ref{lem:partition} we show that there is a $(9+\eps)$-approximate solution with both of the following properties:
\begin{enumerate}
    \item All inliers from the same cell are assigned to a common center.
    \item The inliers belong to at most $k+O(1/\eps^3)$ cells.
\end{enumerate}

The first property relies on Lemma~\ref{lem:few}. Intuitively, for an optimal cluster with $qr^2=\Omega(p)$, we expect to form a cell around its original center (or another sufficiently close center). This holds even for small clusters, since they are sufficiently isolated from other optimal clusters and should have the opportunity to reach the threshold before balls around distant centers reach their points. We use a relatively low threshold of $M=\Theta(\epsilon^2p)$ to ensure that the cells are formed early.

To gain some intuition about the second property, for simplicity assume that a solution takes more than $k$ complete cells as inliers. Suppose a cell $A$ has already formed around center $c$ when another cell $B$ forms around another center at radius $r$ with $q$ points. Consider assigning $B$ to $c$. Each point in $B$ must be at distance at least $r$ from $c$, since otherwise it would have already joined $A$, so their assignment cost alone is at least $qr^2\geq M$. Hence each additional cell should account for a cost of $\Omega(M)$, so we can afford only $O(\opt/M)$ additional cells. One may be concerned that the optimal solution keeps only a few points from each of many cells, in which case the above argument no longer works. However, we have the freedom to choose a different set of $z$ outliers. We show that by exchanging some inliers with outliers, we can concentrate the inliers in at most $k+1+O(\opt/M)$ cells while still achieving the desired approximation ratio. Since $M=\Theta(\eps^2p)$ and $\opt/p = O(1/\eps)$, this gives $O(1/\eps^3)$ additional cells.

\paragraph{Choosing the centers and the outliers.}
Given the two properties above, it remains to choose which cells contain inliers and assign each chosen cell to one of $k$ centers. We first consider a simple case: if at most $k$ cells contain inliers, we can open a separate center for each. We simply enumerate the corresponding center and determine the optimal cost to keep a certain number of inliers from a cell. A two-dimensional dynamic program finds the optimal configuration to choose at most $k$ cells and choose a total of $n-z$ inliers from these cells.

If $k+1$ cells contain inliers, we can guess a pair of cells that share a center, treat them as a single cell and run the above dynamic program. More generally, if $k+L$ cells contain inliers, we can partition them into $k$ groups, each served by the same center, so that at most $2L$ cells belong to non-singleton groups. Since $L=O(1/\eps^3)$, we can use the standard tool of color coding to efficiently and implicitly enumerate orderings of the cells with the following guarantee: for any such grouping, there is an ordering in which cells in each non-singleton group appear in an interval that does not contain other cells from non-singleton groups. The dynamic program thus only needs to remember the center of one such group at a time.

\subsection{Organization}

In Section~\ref{sec:prelim}, we formally define the problem and introduce the tools we use. In Section~\ref{sec:algo} we present our algorithm and prove its approximation guarantee. Section~\ref{sec:impl} gives the implementation details and analyzes the running time.

\section{Preliminaries}
\label{sec:prelim}

Throughout, we write $(a)_+ := \max\{a,0\}$ for $a\in\mathbb{R}$ and $[r] := \{1,\dots,r\}$ for a positive integer $r$.

\subsection{Problem Setting}

In $k$-Means with Outliers, we are given a set $X$ of $n$ points, a set $\F$ of candidate centers, a metric $d$ on $X\cup\F$, and integers $1\leq k\leq|\F|$ and $0\leq z\leq n$. The goal is to open a set $C$ of $k$ centers in $\F$ and discard $z$ points of $X$ so as to minimize the $k$-Means cost of the remaining points. We call the discarded points \emph{outliers} and the remaining $m:=n-z$ points \emph{inliers}. Write $N:=n+|\F|$.

For a set of centers $C\subseteq\F$, let $d(x,C):=\min_{c\in C}d(x,c)$ denote the distance between $x$ and $C$. Let $f(Y,C):=\sum_{x\in Y}d(x,C)^2$ denote the $k$-Means cost of assigning all points in $Y$ to centers in $C$. Then we can formally define the $k$-Means with Outliers objective: given a set of $k$ centers $C$, the assignment cost of $X$ is
\[
    f_z(X,C):=\min_{Z\subseteq X,|Z|=z}f(X\setminus Z,C)=\min_{Y\subseteq X,\,|Y|=m}f(Y,C) ~,
\]
which is essentially removing the $z$ points with largest distances to $C$ and summing the squared distances of the remaining points. The optimal solution finds $C$ that minimizes $f_z(X,C)$. We write
\[
\opt:=\min_{C\subseteq\F,\,|C|=k}f_z(X,C)
\]
for the cost of the optimal solution.

If $k=1$, we simply enumerate every center. If $m\leq k$, we take the $m$ points closest to $\F$ and open a nearest center for each. Henceforth we assume the input instance is non-trivial: $2\leq k<m$. We assume that there is a fixed ordering over $X$ and $\F$, respectively, and break ties according to these orderings by default, unless otherwise specified.

\subsection{Facility Location with Outliers}
\label{sec:facility}

For an opening cost $p>0$, the objective of Facility Location with Outliers is to minimize $f_z(X,C)+p|C|$ over $C\subseteq\F$. We use the classical primal-dual algorithm of Jain and Vazirani~\cite{jacm/JainV01} for standard Facility Location and stop it early in the same way as Charikar et al.~\cite{soda/CharikarKMN01}. We adapt it to squared distances and provide the full details of the algorithm and its analysis for completeness. This will be a subroutine of our main algorithm, where we run it using different values of $p$. 

\paragraph{Phase 1: Growing the dual variables.}
We maintain a budget (dual variable) $\alpha_x\geq 0$ for each point $x\in X$. Initially all points are \emph{active} with $\alpha_x=0$, and we increase the budgets of all active points at a uniform rate. Simultaneously for every candidate center $c\in\F$, imagine that $x$'s budget first pays for the assignment cost $d(x,c)^2$, and then contributes the remainder $g_x(c):=(\alpha_x-d(x,c)^2)_+$ toward collectively paying for the cost of opening $c$.

Call $S_c:=\{x\in X: g_x(c)>0\}$ the set of \emph{contributors} to $c$. A center $c$ becomes \emph{tight} when the collective contribution $\sum_{x\in X}g_x(c)$ reaches $p$. As soon as an active point $x$ can afford its assignment cost to some tight center $c$ (i.e., $d(x,c)^2\leq\alpha_x$), we \emph{deactivate} $x$---freezing $\alpha_x$, and hence its current contributions $g_x(c')$ to all $c'\in\F$---and record its nearest tight center as its \emph{witness}. At each time, we identify all newly tight centers before processing deactivations in the fixed order. We \emph{stop} at the $m$-th deactivation and denote the stopping time by $t$, leaving the $z$ still-active points as tentative outliers.

Once a center $c$ becomes tight, all of its active contributors are immediately deactivated unless we stop during this event. Any other active point $x$ is deactivated as soon as $\alpha_x$ reaches $d(x,c)^2$, provided we have not already stopped. Thus no contribution to $c$ can increase after it becomes tight, and $\sum_{x\in X}g_x(c)\leq p$ for every $c\in\F$. Upon stopping, every tentative outlier has $\alpha_x=t$ and every deactivated point has $\alpha_x\leq t$, so $E:=\{x\in X\mid\alpha_x<t\}$ is contained in the $m$ deactivated points. Let $D:=\sum_{x\in X}\alpha_x-zt$, then $D$ is equal to the sum of the $m$ smallest budgets, attained by any $m$ points containing $E$. 

For any nonempty $C\subseteq\F$, each $x\in X$ satisfies $\alpha_x\leq\min\{d(x,C)^2,t\}+g_x(c)$ for its nearest center $c\in C$ (since $\alpha_x\leq t$ and $\alpha_x-d(x,c)^2\leq g_x(c)$). Summing over $x\in X$, subtracting $zt$, and then bounding $\min\{d(x,C)^2,t\}$ by $t$ on the $z$ points farthest from $C$ gives
\begin{equation}
\label{eq:dual}
\begin{aligned}
    D = \sum_{x\in X}\alpha_x - zt
      &\leq \sum_{x\in X}\min\{d(x,C)^2,t\} - zt + \sum_{c\in C}\sum_{x\in X}g_x(c)\\
      &\leq f_z(X,C)+|C|p ~.
\end{aligned}
\end{equation}
In particular, taking $C$ to be the optimal set of centers for the original $k$-Means with Outliers problem gives $D\leq\opt+kp$.

\paragraph{Phase 2: Selecting centers.}
Ideally, if we can choose centers $C\subseteq \F$ and $m$ inliers containing $E$ so that each inlier $x$ is within distance $3\sqrt{\alpha_x}$ of $C$, then their assignment cost is at most $9D$. Accordingly, we say that $C\subseteq\F$ \emph{covers} $x$ if $d(x,C)\leq3\sqrt{\alpha_x}$, and call $C$ an \emph{$m$-cover} if it covers $E$ and at least $m$ points in total.

After the dual-growing phase, we apply the following \emph{greedy rule}: start with $C=\emptyset$ covering no points, then repeatedly add the witness of the first uncovered point in the order of deactivation until $C$ is an $m$-cover. This process terminates since each deactivated point $x$ can always be covered by its witness (at distance at most $\sqrt{\alpha_x}$).

Any $m$-cover $C$ already has assignment cost at most $9D\leq 9(\opt+kp)$. Since we ultimately want a $k$-Means with Outliers bound with no $kp$ term when $|C|=k$, we strengthen this by also charging $9p$ per open center (except possibly the last) against $9D$: we pay each center's opening cost $p$ from a disjoint set of contributors among the $m$ chosen inliers, as in~\cite{jacm/JainV01,siamcomp/AhmadianNSW20}. 

Call a set $G$ of tight centers \emph{contributor-disjoint} if their contributor sets $S_c$ ($c\in G$) are pairwise disjoint. For any $m$-cover $C$ and any contributor-disjoint subset $G\subseteq C$ with $|E\cup\bigcup_{c\in G}S_c|\leq m$, we can extend $E\cup\bigcup_{c\in G}S_c$ with additional covered points to a set $Y$ of $m$ inliers of total budget $D$, giving
\begin{equation}
    \label{eq:subtract}
    \begin{aligned}
        f_z(X,C) &\leq \sum_{c\in G}\sum_{x\in S_c}d(x,c)^2 + \sum_{x\in Y\setminus\bigcup_{c\in G}S_c}d(x,C)^2 \\
        &\leq \sum_{c\in G}\left(\sum_{x\in S_c}\alpha_x - p\right) + \sum_{x\in Y\setminus\bigcup_{c\in G}S_c}9\alpha_x \\
        &\leq 9\left(\sum_{c\in G}\sum_{x\in S_c}\alpha_x - \sum_{c\in G}p\right) + \sum_{x\in Y\setminus\bigcup_{c\in G}S_c}9\alpha_x\\
        &= 9\left(\sum_{x\in Y}\alpha_x - |G|p\right) = 9(D-|G|p) ~.
    \end{aligned}
\end{equation}

The following claim shows that every center added by the greedy rule has contributors disjoint from all previously selected centers~\cite{soda/CharikarKMN01,soda/Chen08,ort/RenT21}.

\begin{claim}
\label{clm:greedy}
    When the greedy rule adds the witness $c$ of an uncovered point $x$ to $C$, the contributor set $S_c$ is disjoint from $S_{c'}$ for every $c'\in C$. Moreover, if $x\in E$ then $S_c\subseteq E$.
\end{claim}
\begin{proof}
    Every $y\in S_c$ has $\alpha_y\leq\alpha_x$, since $c$ was already tight when $x$ was deactivated; in particular, $x\in E$ implies $S_c\subseteq E$. For contradiction suppose there is $y\in S_c\cap S_{c'}$ for some $c'\in C$, then $d(c,y)<\sqrt{\alpha_y}$ and $d(y,c')<\sqrt{\alpha_y}$, so
    \[
        d(x,c')\leq d(x,c)+d(c,y)+d(y,c')\leq\sqrt{\alpha_x}+2\sqrt{\alpha_y}\leq3\sqrt{\alpha_x} ~,
    \]
    contradicting that $x$ is uncovered by $C$.
\end{proof}

Call a contributor-disjoint set $G$ \emph{admissible} if $|E\cup\bigcup_{c\in G}S_c|\leq m$. We make the following observation, which also applies when starting the greedy rule with an arbitrary set of centers. Suppose the greedy rule adds $c$ to $T$ without completing an $m$-cover. Then $G\cup\{c\}$ is admissible for every admissible $G\subseteq T$. Indeed, Claim~\ref{clm:greedy} guarantees contributor-disjointness. If $c$ is the witness of a point in $E$, then $S_c\subseteq E$. Otherwise $T$ already covers $E$, so $T\cup\{c\}$ covers fewer than $m$ points, including $E$ and all contributors to its centers. In particular, starting from $\emptyset$, all but the last selected center form an admissible set. Thus~\eqref{eq:subtract} gives $f_z(X,C)\leq9(D-(|C|-1)p)$.

\section{The Algorithm and Approximation Guarantee}
\label{sec:algo}

\subsection{Finding an Initial Solution}

For each opening cost $p>0$, let $q(p)$ be the number of centers selected by the greedy rule in Section~\ref{sec:facility}. Ideally, we would like to find some $p$ such that $q(p)=k$, in which case~\eqref{eq:subtract} gives an assignment cost of at most $9(D-(k-1)p)\leq 9(\opt+kp)-9(k-1)p = 9\opt+9p$. However, $q(p)$ may skip $k$ altogether. In the main case, \emph{parametric search} (Section~\ref{sec:search}) gives two greedy solutions at arbitrarily close opening costs, one with at most $k$ centers and the other with more than $k$. We show how to combine them to obtain the following guarantee.

\begin{lemma}
\label{lem:price}
    We can find $p\geq0$ and a feasible solution to the original $k$-Means with Outliers instance with cost at most $9\opt+18p$. If $p>0$, the dual values at $p$ satisfy $D\geq kp$.
\end{lemma}

\begin{proof}
    Set $q(0)=k+1$. The parametric search returns an interval $(a,b)$ with $0\leq a<b$ satisfying the following two properties:
    \begin{enumerate}
        \item $q(b)\leq k$ and $q(a)>k$.
        \item The greedy rule selects the same centers in the same order for every opening cost in $(a,b)$.
    \end{enumerate}
    Let $C'$ be this common list of centers. Set $p=a$ if $|C'|\leq k$, and $p=b$ otherwise.
    
   If $p=0$, then $|C'|\leq k$ and $f_z(X,C')\leq 9(\opt+kp')$ for every $p'\in(0,b)$. Letting $p'\to 0$ gives $f_z(X,C')\leq 9\opt$. 
   
   From now on assume $p>0$. Running the greedy rule at $p$ gives us another solution $C$. By our choice of $p$, one of $C$ and $C'$ contains at most $k$ centers and the other contains more than $k$. However, if the smaller one contains $s<k$ centers, then~\eqref{eq:subtract} only guarantees an assignment cost of $9\opt+9(k-s+1)p$, which can be large when $s$ is much smaller than $k$. So we need to somehow interpolate between the two solutions. Before doing so, we first show that the guarantees of Section~\ref{sec:facility} for both solutions hold with respect to the same dual values.

    \paragraph{Continuity.}
    We show that the dual values at $p'$ converge to those at $p$ as $p'\in(a,b)$ tends to $p$, adapting an argument from~\cite{stoc/CharikarP01,icalp/AhmadianS16,soda/BuchemERW24}. For the analysis, continue Phase~1 of the algorithm in Section~\ref{sec:facility} until all points are deactivated. It suffices to prove continuity of the resulting values, since capping them at the $m$-th smallest one recovers the original dual values.

    Let $\beta$ be the uncapped vector at $p$. The corresponding vectors at $p'$ are bounded since each point $x$ has value at most $d(x,\F)^2+p'$. Consider any subsequential limit $\beta'$. Passing to a further subsequence, we may assume that all witnesses are fixed.

    Under $\beta$, every center receives at most $p$ and each point $x$ has a tight witness $c$ with $d(x,c)^2\leq\beta_x$ and $\beta_y\leq\beta_x$ for every contributor $y$ to $c$. The same holds for $\beta'$ since every positive contribution in the limit is eventually positive along the subsequence.

    Suppose $\beta\neq\beta'$. Among points where they differ, choose $x$ minimizing $\min\{\beta_x,\beta'_x\}$, say $\beta_x<\beta'_x$. Then $x$ contributes strictly more under $\beta'$ to its witness under $\beta$. Since this witness already receives $p$, some contributor $y$ satisfies $\beta'_y<\beta_y\leq\beta_x$, contradicting minimality of $x$. Thus $\beta=\beta'$, proving continuity.

        \paragraph{Interpolating between the two solutions.}
    By continuity, both $C$ and $C'$ are $m$-covers at $p$, each with all but its last center forming an admissible set. Indeed, tightness and coverage persist in the limit, while $E$ and the contributor sets can only shrink. Applying~\eqref{eq:subtract} to the larger solution with its first $k$ centers as $G$ gives $D\geq kp$.

    We seek an admissible set of $k-2$ centers that can be completed to an $m$-cover by adding at most two centers. Let $A$ consist of all but the last two centers of the smaller solution (possibly $A=\emptyset$), and $B$ of the first $k-2$ centers of the larger solution. We maintain that both sets are admissible, $|A|\leq|B|=k-2$, and $A$ can be completed by adding at most two centers.

    While $A\nsubseteq B$, choose $u\in A\setminus B$ and $v\in B\setminus A$. Starting from $T=(A\cap B)\cup\{u,v\}$, apply the greedy rule until $|T|=k-1$ or at most one further greedy insertion suffices to obtain an $m$-cover.

    Both $T\setminus\{v\}$ and $T\setminus\{u\}$ are initially admissible as subsets of $A$ and $B$, respectively, and remain admissible by the observation following Claim~\ref{clm:greedy}. We update one of the two sets.
    \begin{itemize}
        \item If $|T|=k-1$, replace $B$ by $T\setminus\{v\}$.
        \item Otherwise replace $A$ by $T\setminus\{u\}$, which can be completed by adding $u$ and at most one more center.
    \end{itemize}
    Either update increases $|A\cap B|$ by at least one, so $A\subseteq B$ after at most $k-2$ iterations.
    
    Finally, let $H$ be a set of at most two centers completing $A$. Since $A\cup H\subseteq B\cup H$, the latter is an $m$-cover of size at most $k$. Applying~\eqref{eq:subtract} with $G=B$ gives
    \[
        f_z(X,B\cup H)\leq9(D-(k-2)p)\leq9\opt+18p ~. \qedhere
    \]
\end{proof}

\subsection{Structure of the Optimal Clusters}
\label{sec:separation}

For the rest of Section~\ref{sec:algo}, assume that Lemma~\ref{lem:price} returns $p>0$, so $D\geq kp$. Fix an optimal solution with centers $C^*=\{c_1,\ldots,c_k\}$ and inliers $P$. Assign each inlier to a nearest optimal center and let $P_i$ be the cluster served by $c_i$. Write $b_x:=d(x,C^*)$ for $x\in X$, $q_i:=|P_i|$ and $r_i:=d(c_i,C^*\setminus\{c_i\})$.

\begin{lemma}
\label{lem:few}
    All but at most $16\opt/p$ optimal clusters satisfy $q_i r_i^2\geq p/2$.
\end{lemma}

\begin{proof}
    Let $I:=\{i\in[k]\mid q_ir_i^2<p/2\}$. Consider an alternative assignment of $P$ obtained by assigning each $P_i$ with $i\in I$ as a whole to the nearest optimal center in $C^*\setminus \{c_i\}$. By the triangle inequality, each reassigned point $x\in P_i$ has distance at most $b_x+r_i$ to the new center and thus incurs a cost of at most $(b_x+r_i)^2\leq3b_x^2+\frac32r_i^2$. Hence the alternative assignment has cost at most 
    \[
    \sum_{x\in P_i:i\not\in I}b_x^2+3\sum_{x\in P_i:i\in I}b_x^2+\frac32\sum_{i\in I}q_ir_i^2\leq3\opt+\frac34|I|p ~.
    \]

    Let $P_i'$ be the set of points assigned to $c_i$ in the alternative assignment. We apply $\alpha_x\leq d(x,c_i)^2+g_x(c_i)$ to each point $x$ assigned to $c_i$ in either assignment. For each $i\in I$, we have $P_i\cap P_i'=\emptyset$, since all points originally assigned to $c_i$ are reassigned to other centers. Thus
    \[
        \sum_{x\in P_i}g_x(c_i)+\sum_{x\in P_i'}g_x(c_i)
        =\sum_{x\in P_i\cup P_i'}g_x(c_i)\leq\sum_{x\in X}g_x(c_i)\leq p ~.
    \]
    For each $i\notin I$, we simply upper bound this by $2p$.
    
    Upper bounding $2\sum_{x\in P}\alpha_x$ by summing over the two assignments gives
    \begin{align*}
        2kp\leq 2D &\leq 2\sum_{x\in P}\alpha_x\\
        &\leq \sum_{i=1}^k\left(\sum_{x\in P_i}d(x,c_i)^2+\sum_{x\in P_i}g_x(c_i)\right)+\sum_{i=1}^k\left(\sum_{x\in P_i'}d(x,c_i)^2+\sum_{x\in P_i'}g_x(c_i)\right)\\
        &\leq \opt+\left(3\opt+\frac34|I|p\right)+|I|p+2(k-|I|)p\\
        &=4\opt + 2kp-\frac14|I|p ~.
    \end{align*}
    Rearranging gives $|I|\leq16\opt/p$.
\end{proof}

\subsection{The Algorithm}
\label{sec:algorithm}

Lemma~\ref{lem:few} suggests growing a ball of radius proportional to $\sqrt{p/q_i}$ around $c_i$ to recover most of the optimal clusters. Since we know neither $c_i$ nor $q_i$, we grow balls around all candidate centers, counting the points in each ball to determine when to form a cell.

\begin{figure}[ht]
    \centering
    \begin{tikzpicture}[paper,x=.69cm,y=.69cm]
     \foreach \offset/\rr/\stage/\rt/\rank in {0/1/1/1/4,7.5/1.2/2/{6/5}/3,15/1.414214/3/{\sqrt{2}}/2}{
      \begin{scope}[shift={(\offset,0)}]
       \filldraw[fill=sea!8,draw=sea,thick] (0,0) circle[radius=\rr];
       \ifnum\stage=3
        \filldraw[fill=rust!8,draw=rust,thick] (4,0) circle[radius=\rr];
       \else
        \draw[guide] (4,0) circle[radius=\rr];
       \fi
       \foreach \x/\y in {-.68/-.27,-.36/.65,.55/.1,.22/-.74}
          \node[client,fill=sea] at (\x,\y) {};
       \node[site,draw=sea] at (0,0) {};
       \node[site] at (4,0) {};
       \ifnum\stage=1
         \node[client,fill=white,draw=ink,line width=.7pt] at (.96,.72) {};
       \else
         \node[client,fill=sea] at (.96,.72) {};
       \fi
       \foreach \x/\y in {3.48/.4,4.56/-.35}{
        \ifnum\stage=3
         \node[client,fill=rust] at (\x,\y) {};
        \else
         \node[client,fill=white,draw=ink,line width=.7pt] at (\x,\y) {};
        \fi
       }
       \node at (2,1.92) {$r=\rt,\quad \lceil M/r^2\rceil=\rank$};
      \end{scope}
     }
     \draw[slate!40] (5.75,-1.38)--(5.75,2.23) (13.25,-1.38)--(13.25,2.23);
    \end{tikzpicture}
    \caption{An illustration of the ball-growing procedure with $M=4$. Squares denote centers, solid dots denote points belonging to a cell, and empty dots denote points not yet assigned to a cell. Four points form a cell at $r=1$. A fifth joins at $r=6/5$. The two remaining points, although in a small cluster, form their own cell when $r$ further increases to $\sqrt{2}$. }
    \label{fig:grow}
\end{figure}
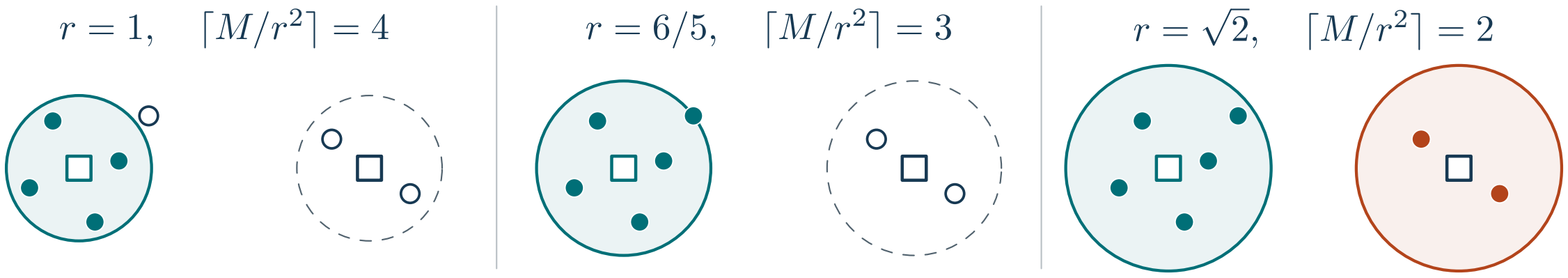

We gradually increase the radius $r$ of all balls, and let $n_v(r)$ maintain the number of points within distance $r$ of $v$ that do not yet belong to a cell. At each radius, we first add points to existing cells and then form new cells. We update all such counts as soon as a point joins a cell. Algorithm~\ref{alg:main} gives the details of this process as well as the complete main algorithm. See Figure~\ref{fig:grow} for an illustration.

\begin{algorithm}[ht]
    \caption{$k$-Means with Outliers}
    \label{alg:main}
    Obtain $p$ and an initial solution by Lemma~\ref{lem:price}. If $p=0$, return this solution\;
    Set $M\gets(\eps/225)^2p$ and $r\gets0$. Start with no cells\;
    \While{some point belongs to no cell}{
        Increase $r$ until $n_v(r)>0$ for some existing cell $X_v$ or $n_v(r)r^2\geq M$ for some $v\in\F$ without a cell\;
        \While{some existing cell $X_v$ has $n_v(r)>0$}{
            Add all points counted by $n_v(r)$ to $X_v$\;
        }
        \While{some $v\in\F$ without a cell satisfies $n_v(r)r^2\geq M$}{
            Take the first such $v$ and form $X_v$ from the points counted by $n_v(r)$\;
        }
    }
    Run the dynamic program of Section~\ref{sec:dp} with $L=1+\lfloor360p/(\eps M)\rfloor$\;
    Return the better between the initial solution and the dynamic program solution\;
\end{algorithm}

Given an assignment of $m$ points to centers, call a cell \emph{nonempty} if it contains at least one of these points, and \emph{empty} otherwise. 

\begin{lemma}
\label{lem:partition}
    There is an assignment of $m$ points to at most $k$ centers with cost at most $(9+\eps)\opt$, in which the inliers belonging to each cell are assigned to the same center, and at most $k+1+20\opt/M$ cells are nonempty.
\end{lemma}

The dynamic program in Section~\ref{sec:dp} returns a feasible solution whose cost is at most that of any assignment satisfying the same two conditions with at most $k+L$ nonempty cells.

\begin{proofof}{the approximation guarantee in Theorem~\ref{thm:main}}
    It suffices to consider the case where the initial solution costs more than $(9+\eps)\opt$. Then $\opt<18p/\eps$ by Lemma~\ref{lem:price}, so the assignment in Lemma~\ref{lem:partition} uses at most $k+1+\lfloor360p/(\eps M)\rfloor=k+L$ nonempty cells. Thus the dynamic program finds a solution of cost at most $(9+\eps)\opt$.
\end{proofof}

\subsection{Proof of Lemma~\ref{lem:partition}}
\label{sec:geometry}

Since Lemma~\ref{lem:partition} is purely existential, the construction in this section is for analysis only: we use the unknown optimal centers $C^*$ and clusters $P_1,\dots,P_k$ to specify both the center assigned to each cell and the $m$ points kept as inliers, and show that it achieves a $(9+\eps)$-approximation. 

Consider assigning each cell $X_v$ as a whole to the optimal center $c(v)$ closest to $v$. Suppose $X_v$ was formed at radius $s_v$ and let $B_v$ denote the original set of points belonging to $X_v$ when it was just formed, so $|B_v|s_v^2\geq M$. Each $x\in X_v$ joins the cell at radius $r(x)=\max\{s_v,d(x,v)\}$. Let $c_x$ be the nearest optimal center to $x$ (so $d(x,c_x)=b_x$), then by the triangle inequality,
\begin{align*}
    d(x,c(v)) &\leq d(x,v)+d(v,c(v))\leq r(x)+d(v,c_x) \\
    &\leq r(x)+d(v,x)+d(x,c_x)\leq 2r(x)+b_x ~.
\end{align*}
Thus each point with $r(x)\leq b_x$, that is, it joins a cell before the ball of its closest optimal center reaches it, incurs assignment cost at most $(3b_x)^2=9b_x^2$. However, for points with $r(x)>b_x$ the above inequality does not provide a good bound. Fortunately, recall from Lemma~\ref{lem:few} that most optimal clusters are sufficiently isolated relative to their sizes. We show that most of the points in most of these clusters will join cells formed sufficiently close to their original centers, so they will still be assigned to their original centers and incur a cost of only $b_x^2$. The key observation is that the savings on these points can compensate for the additional cost of points with $r(x)>b_x$, and eventually lead to a $(9+\eps)$-approximation.

\subsubsection{Structure of the Cell Partition}
Fix a nonempty optimal cluster $P_i$. For any radius $r>0$,
\begin{equation}
    \label{eq:counts}
    |\{x\in P_i\mid b_x<r\leq r(x)\}|\leq M/r^2 ~.
\end{equation}
Indeed, just before radius $r$, these points are in the ball around $c_i$ and belong to no cell. If there were more than $M/r^2$ of them, the ball would already have formed a cell and taken them.

\begin{figure}[ht]
    \centering
    \begin{tikzpicture}[paper,x=1.22cm,y=1.22cm]
        \filldraw[fill=sea!8,draw=sea,thick] (2.5,0) circle[radius=1.55];
        \draw[guide] (0,0) circle[radius=1.55];

        \draw[slate!45,densely dotted] (-3.0,0)--(-3.0,-1.95) (2.5,0)--(2.5,-1.95);

        \draw[ink,line width=1pt] (-3.0,0)--(0,0);
        \draw[sea,line width=1pt] (0,0)--(2.5,0);
        \draw[ink] (0,0)--(1.25,0.84) node[midway,sloped,above=1pt] {$\scriptstyle b_x\leq\tau_i$};
        \draw[sea] (1.25,0.84)--(2.5,0) node[midway,sloped,above=1pt,sea] {$\scriptstyle d(x,v)\leq\tau_i$};

        \draw[slate,->] (0,0)--(220:1.55) node[midway,above left=-1pt] {$\tau_i$};
        \draw[sea,->] (2.5,0)--(4.05,0) node[midway,above=1pt] {$\tau_i$};

        \node[above=2pt] at (-2.25,0) {$b_y$};
        \node[below=5pt,sea,fill=white,fill opacity=0.85,text opacity=1,inner sep=1.5pt] at (1.25,0) {$d(c_i,v)\leq 2\tau_i$};

        \node[client,fill=rust,minimum size=6.5pt] at (-3.0,0) {};
        \node[site] at (0,0) {};
        \node[site,draw=sea] at (2.5,0) {};
        \node[client,fill=sea] at (1.25,0.84) {};

        \node[above=4pt] at (-3.0,0) {$y$};
        \node[below=5pt] at (0,0) {$c_i$};
        \node[below=5pt] at (2.5,0) {$v$};
        \node[above=3pt] at (1.25,0.84) {$x$};

        \draw[rust,|-|] (-3.0,-1.95)--(2.5,-1.95)
            node[midway,below=3pt] {$r(y)\leq d(y,v)\leq b_y+2\tau_i$};
    \end{tikzpicture}
    \caption{Illustration of the first inequality in~\eqref{eq:first}. At radius $\tau_i$, the ball around $c_i$ (dashed) and the growing cell $X_v$ (shaded) both contain $x\in P_i$, so $d(c_i,v)\leq 2\tau_i$. Any other point $y\in P_i$ is therefore reached by the ball around $v$ by radius $b_y+2\tau_i$.}
    \label{fig:r(y)illustration}
\end{figure}
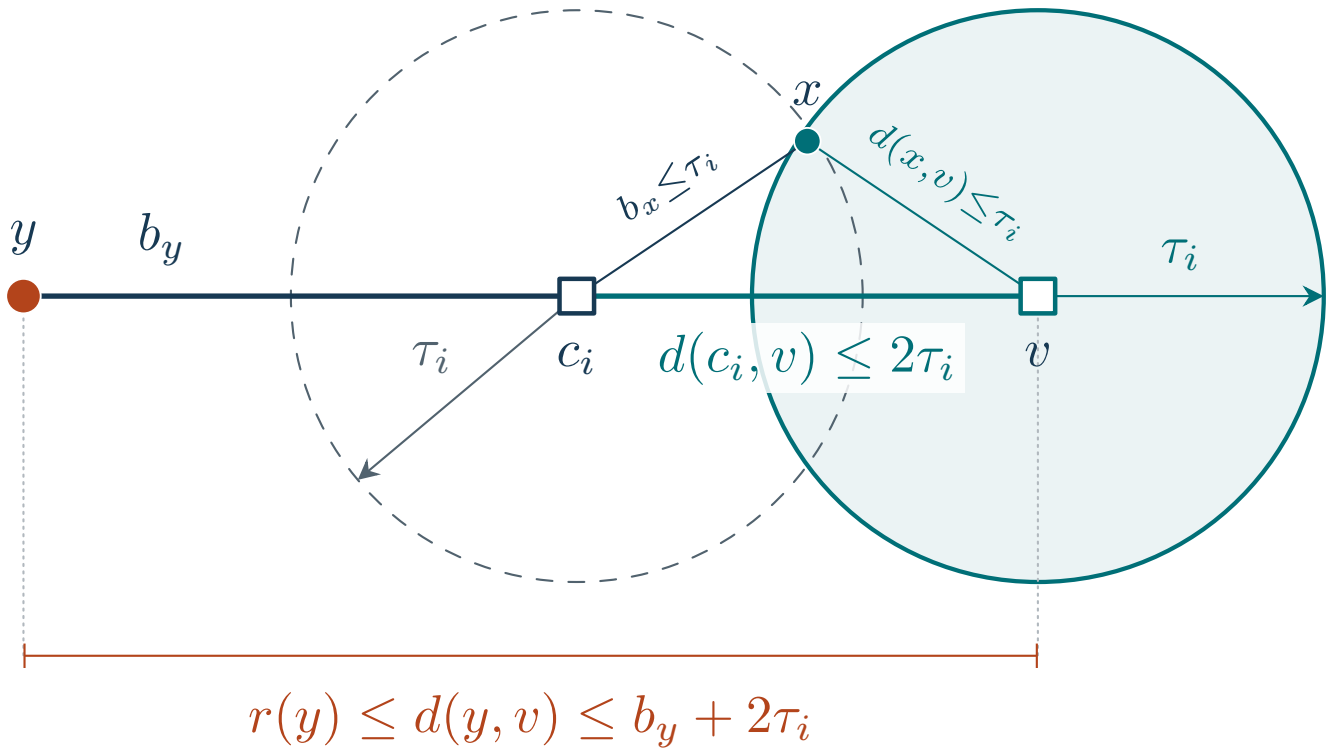

Let $\tau_i:=\min_{x\in P_i}\max\{b_x,r(x)\}$ be the first radius at which the ball around $c_i$ contains a point of $P_i$ belonging to a cell. We claim that
\begin{equation}
    \label{eq:first}
    r(y)\leq b_y+2\tau_i\quad(y\in P_i) ~,\qquad
    \sum_{y\in P_i}(\tau_i^2-b_y^2)_+\leq M ~.
\end{equation}
For the first inequality, suppose $x$ attains the minimum that defines $\tau_i$, and $x$ belongs to cell $X_v$. Then $s_v\leq r(x)\leq\tau_i$ and thus
\[
d(v,c_i)\leq d(v,x)+d(x,c_i) = d(v,x)+b_x\leq2\tau_i ~.
\]
For each $y\in P_i$, this gives $d(y,v)\leq d(y,c_i)+d(c_i,v)\leq b_y+2\tau_i$, so the ball around $v$ reaches each $y\in P_i$ by radius $b_y+2\tau_i$, at which point $y$ must belong to some cell. Figure~\ref{fig:r(y)illustration} illustrates the key inequalities involved in this proof.

For the second inequality, $b_y<\tau_i$ implies $r(y)\geq\tau_i$ by definition. By~\eqref{eq:counts} there are at most $M/\tau_i^2$ such points, each contributing at most $\tau_i^2$ to the left hand side.

Next, we identify the points of $P_i$ that lie close to $c_i$ and join a cell early; we will keep all such points as inliers. Using $r_i$ ensures that they keep their original center $c_i$, while the stopping time $t$ from Section~\ref{sec:facility} allows us to bound cells formed by optimal outliers. Define
\[
    \rho_i:=\min\{r_i/4,\sqrt{t/18}\} ~,\qquad Q_i:=\{x\in P_i\mid \max\{b_x,r(x)\}<\rho_i\} ~.
\]
For any point $x\in Q_i$ belonging to a cell $X_v$, we have $s_v\leq r(x)<\rho_i$ and
\[
    d(v,c_i)\leq d(v,x)+d(x,c_i)\leq r(x)+b_x<2\rho_i\leq r_i/2 ~.
\]
Since every other optimal center $c_j$ ($j\neq i$) satisfies $d(c_i,c_j)\geq r_i$, the triangle inequality gives
\[
    d(v,c_j)\geq d(c_i,c_j)-d(v,c_i)>r_i-r_i/2=r_i/2>d(v,c_i) ~.
\]
Thus $c(v)=c_i$, meaning every point of $Q_i$ is still assigned to its original center $c_i$. In particular, this also implies that each cell $X_v$ intersects at most one set $Q_i$.

\begin{claim}
    \label{clm:complete}
    At most $k+10\opt/M$ cells contain a point of $\bigcup_i Q_i$.
\end{claim}
\begin{proof}
    We prove the bound by a charging argument: we assign each point in $X$ a nonnegative weight, with total weight at most $\tfrac{10}{9}\opt$, and show that whenever $h\geq1$ cells intersect $Q_i$, their pairwise disjoint initial sets $B_v$ carry total weight at least $(h-1)M/9$; hence not many distinct cells can intersect $\bigcup_i Q_i$.

    \paragraph{\textnormal{\emph{Step 1: Assigning point weights.}}}
    A cell intersecting $Q_i$ may be formed by optimal outliers, which contribute nothing to $\opt$. To account for such cells, apply the first inequality of~\eqref{eq:dual} with $C=C^*$, using $\sum_{x\in X}g_x(c)\leq p$ for each $c\in C^*$ and distributing $-zt$ over the $z$ optimal outliers $y\notin P$:
    \begin{align*}
        kp\leq D &\leq kp+\sum_{y\in X}\min\{b_y^2,t\}-zt \\
        &= kp+\sum_{y\in P}\min\{b_y^2,t\}-\sum_{y\notin P}(t-b_y^2)_+
        \leq kp+\opt-\sum_{y\notin P}(t-b_y^2)_+ ~,
    \end{align*}
    so $\sum_{y\notin P}(t-b_y^2)_+\leq\opt$. Give each optimal inlier $y\in P$ weight $b_y^2$ and each optimal outlier $y\notin P$ weight $(t-b_y^2)_+/9$. The total weight of $X$ is then at most $\opt+\opt/9=\tfrac{10}{9}\opt$.

    \paragraph{\textnormal{\emph{Step 2: Lower-bounding the cells intersecting $Q_i$.}}}
    Fix a cluster $P_i$ and suppose $h\geq1$ cells intersect $Q_i$. We show that their initial sets $B_v$ have total weight at least $(h-1)M/9$. Temporarily raise the weight of each $y\in P_i$ to $\max\{b_y^2,\tau_i^2\}$ so that even points of $P_i$ close to $c_i$ can pay for their cell's formation radius; by~\eqref{eq:first}, this increases the total weight by $\sum_{y\in P_i}(\tau_i^2-b_y^2)_+\leq M$.

    Consider any cell $X_v$ intersecting $Q_i$. Since $s_v<\rho_i$ and $d(v,c_i)<2\rho_i$, every initial point $y\in B_v$ satisfies $d(y,c_i)\leq d(y,v)+d(v,c_i)\leq s_v+d(v,c_i)<3\rho_i$. Its (increased) weight satisfies:
    \begin{itemize}
        \item $y\in B_v\cap P_i$: by~\eqref{eq:first}, $s_v=r(y)\leq b_y+2\tau_i\leq3\max\{b_y,\tau_i\}$, so its increased weight is $\max\{b_y^2,\tau_i^2\}\geq s_v^2/9$.
        \item $y\in B_v\cap P_j$ ($j\neq i$): $b_y=d(y,c_j)\geq d(c_i,c_j)-d(y,c_i)>r_i-3\rho_i\geq\rho_i$, so its weight is $b_y^2>\rho_i^2>s_v^2$.
        \item $y\in B_v\setminus P$: $t-b_y^2\geq t-d(y,c_i)^2>18\rho_i^2-9\rho_i^2=9\rho_i^2$, so its weight is $(t-b_y^2)_+/9>\rho_i^2>s_v^2$.
    \end{itemize}
    Thus every such cell $X_v$ has increased weight at least $|B_v|s_v^2/9\geq M/9$.

    Moreover, since $h\geq1$, $Q_i$ is nonempty and hence $\tau_i=\min_{x\in P_i}\max\{b_x,r(x)\}<\rho_i$. The point $x\in P_i$ attaining $\tau_i$ therefore belongs to $Q_i$, and its cell $X_v$ satisfies $s_v\leq r(x)\leq\tau_i$. Every $y\in B_v\cap P_i$ then has increased weight $\max\{b_y^2,\tau_i^2\}\geq\tau_i^2\geq s_v^2$ (while $y\in B_v\setminus P_i$ already has weight $>s_v^2$), so this cell has increased weight at least $|B_v|s_v^2\geq M$.

    \paragraph{\textnormal{\emph{Step 3: Summing over clusters.}}}
    Across all $h$ cells, the increased weight is at least $M+(h-1)M/9$; undoing the temporary increase of at most $M$ leaves original weight at least $(h-1)M/9$. Since each cell intersects at most one $Q_i$ and the sets $B_v$ are pairwise disjoint, summing over all clusters $P_i$ with $h_i\geq1$ yields
    \[
        \sum_{i:h_i\geq1}(h_i-1)\frac{M}{9}\leq\frac{10}{9}\opt
        \qquad\Longrightarrow\qquad
        \sum_{i:h_i\geq1}h_i\leq k+\frac{10\opt}{M} ~. \qedhere
    \]
\end{proof}

\subsubsection{Choosing the Remaining Inliers and Bounding the Cost}
Keep all points in the sets $Q_i$ as inliers (at most $|P|=m$ points in total). For each remaining point $x\in X_v$, recall that $d(x,c(v))\leq r(x)+d(v,c(v))\leq b_x+2r(x)$. Choose points in increasing order of the proxy distance $r(x)+d(v,c(v))$ until we have $m$ inliers, breaking ties by the fixed order of the centers $v$, so that all initial points $B_v$ of a cell disjoint from all $Q_i$ tie and are chosen together.

Write $f(Y):=\sum_{x\in Y}b_x^2$. Since we could have chosen all points in the sets $P_i\setminus Q_i$, the sum of $[r(x)+d(v,c(v))]^2$ over the newly chosen points plus the original costs on the sets $Q_i$ is at most
\begin{equation}
    \label{eq:cost}
    \sum_i\left(f(Q_i)+\sum_{x\in P_i\setminus Q_i}(b_x+2r(x))^2\right) ~.
\end{equation}
It suffices to bound~\eqref{eq:cost} by $(9+\eps)\opt$. Indeed, in any cell $X_v$ disjoint from all $Q_i$, the points of $B_v$ tie at $s_v+d(v,c(v))$ and appear consecutively before the other points of $X_v$ (which have $r(x)>s_v$). Except possibly in the cell containing the last point chosen, we therefore keep all of $B_v$ whenever we use $X_v$, contributing at least $|B_v|s_v^2\geq M$. Since $(9+\eps)\opt<10\opt$, this adds at most $1+10\opt/M$ cells beyond Claim~\ref{clm:complete}.

\begin{claim}
    \label{clm:wait}
    The contribution of $P_i$ to~\eqref{eq:cost} is at most $(9+6\eps/7)f(P_i)+48M/\eps$. If $|Q_i|\rho_i^2\geq3p/128$, the additive term can be dropped.
\end{claim}
\begin{proof}
    Compared with $(9+6\eps/7)b_x^2$, each $x\in Q_i$ saves at least $8b_x^2$. For $x\in P_i\setminus Q_i$, Cauchy--Schwarz gives
    \[
        (b_x+2r(x))^2\leq3b_x^2+6r(x)^2=(9+6\eps/7)b_x^2+6\big(r(x)^2-(1+\eps/7)b_x^2\big) ~.
    \]
    Thus $x$ incurs an excess of at most six times the length of $((1+\eps/7)b_x^2,r(x)^2]$ (empty if $r(x)^2\leq(1+\eps/7)b_x^2$). Let $\Delta$ be the sum of these lengths; the net excess over $(9+6\eps/7)f(P_i)$ is at most $6\Delta-8f(Q_i)$.

    \emph{General bound ($\Delta\leq 8M/\eps$).}
    Assume $\Delta>0$. For every point $x$ with a nonempty interval, $b_x<r(x)$, so $r(x)=\max\{b_x,r(x)\}\geq\tau_i$ and $r(x)\geq\rho_i$ (as $x\notin Q_i$). By~\eqref{eq:first},
    \[
        \frac{\eps}{8}r(x)^2\leq\frac{\eps}{7+\eps}r(x)^2<r(x)^2-b_x^2\leq2\tau_i(r(x)+b_x)\leq4\tau_i r(x) ~,
    \]
    so $r(x)\leq R:=32\tau_i/\eps$. If $u$ lies in the interval of $x$, then $b_x<\sqrt u\leq\max\{\sqrt u,\tau_i,\rho_i\}\leq r(x)$; by~\eqref{eq:counts} at radius $\max\{\sqrt u,\tau_i,\rho_i\}$, at most $M/\max\{u,\tau_i^2,\rho_i^2\}$ intervals contain $u$. Integrating this count over $u\in[0,R^2]$ gives
    \[
        \Delta\leq\int_0^{R^2}\frac{M}{\max\{u,\tau_i^2\}}\,du=M(1+2\ln(32/\eps))\leq\frac{8M}{\eps} ~,
    \]
    using $\ln(1/\eps)\leq1/\eps-1$, $1+2\ln32<8$, and $\eps<1$. Multiplying by $6$ gives the additive term $48M/\eps$.

    \emph{Dropping the additive term when $|Q_i|\rho_i^2\geq3p/128$.}
    We show $\Delta\leq f(Q_i)$ (so $6\Delta-8f(Q_i)\leq0$). Since $b_x^2\geq r(x)^2-4\tau_i r(x)\geq\rho_i^2-4\tau_i R$, every interval is contained in $[\rho_i^2-4\tau_i R,R^2]$, with at most $M/\rho_i^2$ overlapping at any point. Using $R=32\tau_i/\eps$ and $M=(\eps/225)^2p$,
    \begin{align*}
        \Delta+M &\leq (R^2-\rho_i^2+4\tau_i R)\frac{M}{\rho_i^2}+M
        =(R^2+4\tau_i R)\frac{M}{\rho_i^2} \\
        &\leq \frac{32^2+4\cdot32}{225^2}\frac{p\tau_i^2}{\rho_i^2}
        \leq \frac{3p}{128}\frac{\tau_i^2}{\rho_i^2}
        \leq |Q_i|\tau_i^2\leq f(Q_i)+M ~,
    \end{align*}
    where the last inequality follows by summing $\tau_i^2-b_x^2$ over $Q_i$ and applying~\eqref{eq:first}.
\end{proof}

\paragraph{Bounding the number of exceptions.}
We call a cluster $P_i$ an \emph{exception} if it fails any of the following three conditions:
\begin{itemize}
    \item \emph{$q_it\geq3p/4$:} For $x\in P_i$, we have $\alpha_x\leq t$ and $\alpha_x\leq b_x^2+g_x(c_i)$. Summing over $x\in P$ and using $\sum_{x\in P_i}g_x(c_i)\leq p$ gives
    \[
        kp\leq D\leq\sum_{x\in P}\alpha_x\leq\sum_i\min\{q_it,f(P_i)+p\}\leq\sum_i\big(f(P_i)+\min\{q_it,p\}\big)=\opt+kp-\sum_i(p-q_it)_+ ~,
    \]
    so $\sum_i(p-q_it)_+\leq\opt$ and at most $4\opt/p$ clusters fail $q_it\geq3p/4$.
    \item \emph{$q_ir_i^2\geq p/2$:} By Lemma~\ref{lem:few}, at most $16\opt/p$ clusters fail this condition.
    \item \emph{$f(P_i)\leq p/130$:} Since $\sum_i f(P_i)=\opt$, at most $130\opt/p$ clusters fail this condition.
\end{itemize}
In total, there are at most $(4+16+130)\opt/p=150\opt/p$ exceptions. 

For every remaining cluster, $q_i\rho_i^2=\min\{q_ir_i^2/16,q_it/18\}\geq p/32$ and $f(P_i)+M\leq p/130+(\eps/225)^2p\leq p/128$. Since at most $f(P_i)/\rho_i^2$ points of $P_i$ have $b_x\geq\rho_i$ and at most $M/\rho_i^2$ have $b_x<\rho_i\leq r(x)$ by~\eqref{eq:counts},
\[
    |Q_i|\rho_i^2\geq q_i\rho_i^2-f(P_i)-M\geq q_i\rho_i^2-\frac{p}{128}\geq\frac{p}{32}-\frac{p}{128}=\frac{3p}{128} ~,
\]
so the additive term in Claim~\ref{clm:wait} drops for every remaining cluster.

\begin{proofof}{Lemma~\ref{lem:partition}}
    We assign every chosen inlier in each cell $X_v$ to $c(v)\in C^*$, so at most $k$ centers are used and all inliers of each cell share a center. Summing Claim~\ref{clm:wait} over all clusters, where the additional $48M/\eps$ term is dropped for all but at most $150\opt/p$ exceptions, bounds~\eqref{eq:cost} and hence the assignment cost of our $m$ chosen inliers by
    \begin{align*}
        &~ (9+6\eps/7)\opt+\frac{150\opt}{p}\cdot\frac{48M}{\eps}\\
        \leq &~ (9+6\eps/7)\opt  + \frac{(150\cdot 48)\opt}{p\eps}\cdot \left(\frac{\eps}{225}\right)^2p~\\
        \leq &~ (9+6\eps/7)\opt + (\eps/7)\opt = (9+\eps)\opt ~.
    \end{align*}
    Finally, combining the at most $k+10\opt/M$ cells intersecting $\bigcup_i Q_i$ (Claim~\ref{clm:complete}) with the at most $1+10\opt/M$ additional nonempty cells disjoint from all $Q_i$ gives at most $k+1+20\opt/M$ nonempty cells in total.
\end{proofof}

\section{Implementation and Running Time}
\label{sec:impl}

We count arithmetic operations and comparisons with constant-time access to the distance matrix. We first sort the points by distance to each candidate center in $O(n|\F|\log n)$ time.

\subsection{Finding the Opening Cost}
\label{sec:search}

\paragraph{Evaluating $q(p)$.}
For a center $v$ that is not tight, let $F_v$ be the total contribution from inactive points and $\lambda_1\leq\cdots\leq\lambda_\ell$ the squared distances from $v$ to the active points. If these points stay active, $v$ becomes tight at the unique time $T_v$ satisfying $F_v+\sum_i(T_v-\lambda_i)_+=p$. Evaluating the left-hand side at the $\lambda_i$'s gives
\begin{equation}
    \label{eq:time}
    j=\max\Big\{i\in[\ell]\ \Big|\ F_v+i\lambda_i-\sum_{r=1}^i\lambda_r\leq p\Big\} ~,\qquad
    T_v=\frac{p-F_v+\sum_{r=1}^j\lambda_r}{j} ~.
\end{equation}
Here $j$ counts the active points with $\lambda_i\leq T_v$, and $j\geq1$ since $F_v<p$. The next event time is the minimum of the $T_v$'s and the squared distances from active points to their nearest tight centers. Each event deactivates at least one point, so there are at most $n$ events.

Scanning the sorted lists gives~\eqref{eq:time} for all non-tight centers in $O(n|\F|)$ time per event. Updating the nearest tight centers and the points covered by the greedy rule takes $O(n)$ time per center in each phase. Thus we can evaluate $q(p)$ in $O(n^2|\F|)$ time.

\paragraph{Parametric search.}
Following~\cite{esa/ArcherRS03,soda/BuchemERW24}, we maintain an open interval $(a,b)$ with $q(a)>k$ and $q(b)\leq k$. Initially we take $(0,1+n\max_{x,v}d(x,v)^2)$. Recall that $q(0)=k+1$. At the right endpoint, no center becomes tight by time $\max_{x,v}d(x,v)^2$. Thus when the first center becomes tight, all points can afford it and $q(b)=1$.

To resolve a list of $O(N^2)$ comparisons of affine functions of $p$, sort the distinct intersection points of the compared pairs inside the interval, ignoring identical and parallel functions. At the median intersection $s$, replace $a$ by $s$ if $q(s)>k$, and $b$ by $s$ otherwise. This discards at least half the intersections regardless of whether $q$ is monotone. After $O(\log N)$ evaluations, all comparisons are fixed throughout the remaining interval. The total time per list is $O((N^2+n^2|\F|)\log N)=O(N^3\log N)$.

We simulate Phase~1 on this interval. At the beginning of each event, the dual values of inactive points are affine functions of $p$ and we know the centers to which they contribute. This holds initially. At each event we resolve three lists of comparisons in order.
\begin{enumerate}
    \item Resolve all tests in~\eqref{eq:time} using prefix sums. This fixes each $j$, making each $T_v$ affine.
    \item Compare all pairs of the $O(N)$ candidate event times to determine the next event and all newly tight centers.
    \item Compare this time with every $d(x,v)^2$ to determine deactivations, witnesses and positive contributions.
\end{enumerate}
A final list comparing $d(x,v)^2$ with $9\alpha_x$ for every $x,v$ fixes the greedy choices throughout $(a,b)$. This gives the interval required by Lemma~\ref{lem:price} in $O(nN^3\log N)\leq O(N^4\log N)$ time.

For each exchange in Lemma~\ref{lem:price}, we initialize the distances to $T$ in $O(nk)$ time. In $O(n)$ time we can find the next greedy center, test whether adding it would complete an $m$-cover and update the distances if we insert it. There are at most $k$ such tests per exchange and at most $k-2$ exchanges, giving $O(nk^2)$ time in total.

\subsection{Growing the Balls}

For each $v\in\F$, let $\lambda_1\leq\cdots\leq\lambda_\ell$ be the squared distances from $v$ to points outside all cells. The next event at $v$ occurs at squared radius $\lambda_1$ if $X_v$ exists, and otherwise at $\min_{1\leq j\leq\ell}\max\{\lambda_j,M/j\}$, the earliest time some $j$ points meet the threshold.

At each step, we process the earliest event over all $v$ with the prescribed tie-breaking and recompute the next-event radii, since removing points can only delay the other events. Each event adds at least one point to a cell and takes $O(n|\F|)$ time by scanning the sorted lists, for $O(n^2|\F|)$ time in total.

\subsection{Choosing the Centers and the Outliers}
\label{sec:dp}

Recall that our goal is to find a feasible assignment of $m$ points to at most $k$ centers whose cost is at most that of any assignment in which the inliers of each cell share a center and at most $k+L$ cells are nonempty.

Partition the $w\leq k+L$ nonempty cells into $\min\{w,k\}$ groups, each served by a common center. This is always possible by grouping cells by their assigned centers and splitting groups as needed. Since $|G|\leq2(|G|-1)$ for every non-singleton group $G$, at most $2\sum_G(|G|-1)=2(w-k)_+\leq2L$ cells belong to non-singleton groups.

\paragraph{Color coding.}
To separate the cells in non-singleton groups without guessing them explicitly, we use deterministic color coding~\cite{jacm/AlonYZ95,focs/NaorSS95}. We say that a coloring $\chi:[u]\to[K]$ \emph{colors a subset $R\subseteq[u]$ injectively} if all elements of $R$ receive distinct colors, i.e., $\chi(i)\neq\chi(j)$ for all distinct $i,j\in R$.

\begin{theorem}[{\cite[Theorem~5.18]{sp/CyganFKLMPPS15}}]
\label{thm:color}
    For any integers $1\leq K\leq u$, one can deterministically construct a family of $2^{O(K)}\log(2u)$ functions from $[u]$ to $[K]$ in $2^{O(K)}u\log(2u)$ time such that every subset of $[u]$ of size at most $K$ is colored injectively by at least one function in the family.
\end{theorem}

Intuitively, a uniformly random coloring $\chi:[u]\to[K]$ colors any fixed subset of size at most $K$ injectively with probability at least $K!/K^K\geq e^{-K}$, so $2^{O(K)}\log u$ independent random colorings cover all $\sum_{r=0}^K\binom{u}{r}\leq u^K$ such subsets simultaneously with high probability. Naor et al.~\cite{focs/NaorSS95} derandomize this construction using a $K$-perfect hash family to obtain Theorem~\ref{thm:color}.

Let $u$ be the number of cells (indexed by $[u]$) and set $K:=\min\{u,2L\}$. For each coloring $\chi:[u]\to[K]$ in Theorem~\ref{thm:color}, we consider all permutations of the $K$ colors, and fix an arbitrary order of the cells within each color class. This induces $K!$ permutations for each coloring. 

For any fixed assignment with at most $k+L$ nonempty cells, at most $2L$ cells belong to non-singleton groups, so at least one coloring in Theorem~\ref{thm:color} assigns distinct colors to all these cells. Among the $K!$ permutations of $[K]$, there is therefore at least one in which the colors of each non-singleton group appear consecutively. In the corresponding ordering, any cell between two consecutive cells of the same non-singleton group is either empty or belongs to a singleton group. 

\paragraph{Dynamic program.}
Because only empty cells and singleton groups can intervene between two cells of the same non-singleton group in the target ordering, scanning the cells in that order requires remembering the shared center of only the last non-singleton group. Rather than explicitly enumerating all $K!$ color permutations for each coloring $\chi$, we use a subset dynamic program over $S\subseteq[K]$ that implicitly optimizes over all $K!$ permutations.

Specifically, for each coloring $\chi:[u]\to[K]$, Algorithm~\ref{alg:dp} maintains a table $\mathrm{DP}[S,c,h,j]$ storing the minimum assignment cost after processing the color classes in $S\subseteq[K]$, where $c\in\F\cup\{\bot\}$ is the center of the current active group ($\bot$ if none), $h\in\{0,\dots,k\}$ is the number of groups formed so far, and $j\in\{0,\dots,m\}$ is the number of chosen inliers. For each next color $\gamma\in[K]\setminus S$, an inner loop processes the cells of color $\gamma$ in their fixed order, trying four possible operations at each cell $X_v$: discard all points of $X_v$, form a singleton group (leaving $c$ unchanged), join the current group $c$, or start a new active group at some $c'\in\F$. The last three operations need to further enumerate the number of inliers in the cell. To keep the last transition fast, we first compute $\mathrm{Best}[h,j]:=\min_{c\in\F\cup\{\bot\}}\mathrm{DP}_{i-1}[c,h,j]$ once per cell and reuse it for every new center $c'$.

To verify correctness, observe first that every finite entry $\mathrm{DP}[S,c,h,j]$ opens at most $h$ distinct centers (one per group), so any finite entry with $S=[K]$ and $j=m$ yields a feasible solution to $k$-Means with Outliers. Conversely, fix any assignment using at most $k$ centers and at most $k+L$ nonempty cells in which the inliers of each cell share a center, and consider the coloring $\chi$ and color permutation obtained above. In Algorithm~\ref{alg:dp} for $\chi$, following that permutation of colors, we can start each non-singleton group at its first cell and add all of its subsequent cells via the ``join current group'' transition, since discarding empty cells and forming singleton groups leave $c$ unchanged. Keeping the prescribed number of closest points in each cell and choosing an optimal center for each singleton group can only decrease the cost. Thus Algorithm~\ref{alg:dp} returns a feasible solution at least as cheap as any such assignment.

\begin{proofof}{the running time in Theorem~\ref{thm:main}}
    Sorting all points by distance to each candidate center at the start of Section~\ref{sec:impl} takes $O(n|\F|\log n)=O(N^2\log N)$ time. By Section~\ref{sec:search}, parametric search and the center exchanges in Lemma~\ref{lem:price} take $O(N^4\log N)+O(nk^2)=O(N^4\log N)$ time. Ball growing takes $O(n^2|\F|)=O(N^3)$ time.

    It remains to bound the running time of Algorithm~\ref{alg:dp}. Scanning the pre-sorted distance lists with a separate prefix sum per cell precomputes all tables $f_v(b,c)$ and $f_v(b)$ (along with a minimizing center for each $v,b$) in $O(n|\F|)$ time. By Theorem~\ref{thm:color}, constructing the $2^{O(K)}\log(2u)$ colorings takes $2^{O(K)}u\log(2u)$ time.

    Fix a coloring $\chi$ and a subset $S\subseteq[K]$. Each cell $X_v$ belongs to at most one color class $\gamma\in[K]\setminus S$. When processing $X_{v_i}$, computing $\mathrm{Best}[h,j]$ takes $O(|\F|km)$ time, and the nested loops over $(h,j,b)$ and $c$ or $c'$ take $O(|\F|km|X_{v_i}|)$ time. Summing over all cells (using $\sum_v |X_v|=n$) and all $2^K$ subsets $S\subseteq[K]$ gives $O(2^K|\F|kmn)=O(2^KN^4)$ time per coloring. Multiplying by the $2^{O(K)}\log(2u)$ colorings gives $2^{O(K)}N^4\log N$ since $u\leq n\leq N$. 
    
    Finally, using $K\leq 2L$ and $L=1+\lfloor360p/(\eps M)\rfloor=O(1/\eps^3)$ (since $M=(\eps/225)^2p$), we conclude that the running time of Algorithm~\ref{alg:dp} is $2^{O(1/\eps^3)}N^4\log N$.
    Combining all stages gives total running time $2^{O(1/\eps^3)}N^4\log N$, completing the proof of Theorem~\ref{thm:main}.
\end{proofof}

\begin{algorithm}[!htbp]
    \caption{Dynamic Program for Choosing Centers and Outliers}
    \label{alg:dp}
    For each cell $X_v$, center $c\in\F$, and $b\in[|X_v|]$, compute $f_v(b,c)$ (the sum of the $b$ smallest squared distances from $X_v$ to $c$) and $f_v(b)\gets\min_{c\in\F}f_v(b,c)$\;
    Set $K\gets\min\{u,2L\}$ and construct the family of colorings from Theorem~\ref{thm:color}\;
    \ForEach{coloring $\chi:[u]\to[K]$ in the family}{
        Initialize $\mathrm{DP}[S,c,h,j]\gets\infty$ for all $S\subseteq[K]$, $c\in\F\cup\{\bot\}$, $0\leq h\leq k$, $0\leq j\leq m$, and set $\mathrm{DP}[\emptyset,\bot,0,0]\gets 0$\;
        \For{each $S\subseteq[K]$ in increasing order of $|S|$}{
            \ForEach{color $\gamma\in[K]\setminus S$}{
                Let $X_{v_1},\dots,X_{v_r}$ be the cells of color $\gamma$ in fixed order, and set $\mathrm{DP}_0[c,h,j]\gets \mathrm{DP}[S,c,h,j]$ for all $c,h,j$\;
                \For{$i\gets 1$ \KwTo $r$}{
                    $\mathrm{DP}_i[c,h,j]\gets\mathrm{DP}_{i-1}[c,h,j]$ for all $c,h,j$\tcp*{discard all points}
                    $\mathrm{Best}[h,j]\gets\min_{c\in\F\cup\{\bot\}}\mathrm{DP}_{i-1}[c,h,j]$ for all $h,j$\;
                    \For{all $0\leq h\leq k$, $0\leq j\leq m$, and $1\leq b\leq |X_{v_i}|$ with $j+b\leq m$}{
                        \ForEach{$c\in\F\cup\{\bot\}$}{
                            \If{$h+1\leq k$}{
                                $\mathrm{DP}_i[c,h+1,j+b]\gets\min\{\mathrm{DP}_i[c,h+1,j+b],\,\mathrm{DP}_{i-1}[c,h,j]+f_{v_i}(b)\}$\tcp*{singleton group}
                            }
                            \If{$c\neq\bot$}{
                                $\mathrm{DP}_i[c,h,j+b]\gets\min\{\mathrm{DP}_i[c,h,j+b],\,\mathrm{DP}_{i-1}[c,h,j]+f_{v_i}(b,c)\}$\tcp*{join current group}
                            }
                        }
                        \If{$h+1\leq k$}{
                            \ForEach{$c'\in\F$}{
                                $\mathrm{DP}_i[c',h+1,j+b]\gets\min\{\mathrm{DP}_i[c',h+1,j+b],\,\mathrm{Best}[h,j]+f_{v_i}(b,c')\}$\tcp*{start new group at $c'$}
                            }
                        }
                    }
                }
                $\mathrm{DP}[S\cup\{\gamma\},c,h,j]\gets\min\{\mathrm{DP}[S\cup\{\gamma\},c,h,j],\,\mathrm{DP}_r[c,h,j]\}$ for all $c,h,j$\;
            }
        }
        Record the minimum of $\mathrm{DP}[[K],c,h,m]$ over $c\in\F\cup\{\bot\}$ and $0\leq h\leq k$\;
    }
    Return the cheapest solution found across all colorings (by tracing back the choices)\;
\end{algorithm}

\section{Discussion and Open Questions}

In this work we give a combinatorial algorithm that solves $k$-Means with Outliers and standard $k$-Means in a unified way, instead of reducing $k$-Means with Outliers to a black-box $k$-Means oracle. Our result indicates that the approximability gap between $k$-Means with or without outliers is not very large, and it is an interesting open question whether we can further improve the approximation ratio of $k$-Means with Outliers, possibly by leveraging recent progress on approximating standard $k$-Means via LP-based methods.

Our proofs assume the most general setting with arbitrary metric spaces and a finite set of candidate centers. Thus, another promising direction is to what extent our results can be improved in the Euclidean setting, especially when all points in the Euclidean space can be chosen as centers.

\section*{Acknowledgments}

\paragraph{AI Disclosure.}
The main results are obtained through extensive interaction between the author and GPT-6 Astra and GPT-6.3 Astra. Subsequently, the author used GPT-6.3 Astra and Gemini 4 Neon to help simplify and improve the proofs, search for related work, and polish the exposition of the paper.
All generated content has been reviewed, verified, and finalized by the author, who takes full responsibility for the correctness of the results.

\newpage
\bibliographystyle{alpha}
\bibliography{main}

\end{document}